\documentclass[%
reprint, 
superscriptaddress, 
 amsmath,amssymb,
 aps,
 pra,
floatfix,
]{revtex4-2}

\usepackage{xcolor}
\usepackage{graphicx}
\usepackage{dcolumn}
\usepackage{bm}

\begin{document}

\title{Nonreciprocal generation of magnon cat states via photon counting}

\author{Jiaxin Yang}
\email{yangjx@snnu.edu.cn}
\affiliation{School of Physics and Information Technology, Shaanxi Normal University, Xi'an 710119, China}
\affiliation{Xi'an Key Laboratory of Optical Information Manipulation and Augmentation, Xi'an 710119, China}

\author{Ren-Gang Wan}
\affiliation{School of Physics and Information Technology, Shaanxi Normal University, Xi'an 710119, China}
\affiliation{Xi'an Key Laboratory of Optical Information Manipulation and Augmentation, Xi'an 710119, China}

\author{Hui Sun}
\affiliation{School of Physics and Information Technology, Shaanxi Normal University, Xi'an 710119, China}
\affiliation{Xi'an Key Laboratory of Optical Information Manipulation and Augmentation, Xi'an 710119, China}

\author{Xiao-Tao Xie}
\email{xtxie@snnu.edu.cn}
\affiliation{School of Physics and Information Technology, Shaanxi Normal University, Xi'an 710119, China}
\affiliation{Xi'an Key Laboratory of Optical Information Manipulation and Augmentation, Xi'an 710119, China}

\date{\today}

\begin{abstract}
Nonreciprocal generation of quantum states is of considerable interest in quantum physics and quantum information science. We propose a scheme for the nonreciprocal generation of magnon Schr\"odinger cat states in a waveguide-coupled torus-shaped microwave cavity via photon counting. The nonreciprocity arises from chiral cavity-magnon coupling. At specific positions inside the cavity, the magnon mode of an yttrium iron garnet sphere couples exclusively to one of the two counterpropagating modes. When a squeezed vacuum pulse excites the coupled cavity mode, one- and two-photon detection events in the output field herald approximate odd and even magnon cat states, respectively. In the absence of backscattering, the same pulse incident from the opposite direction leaves the magnon mode in its vacuum state. Reversing the bias magnetic field switches the input direction for cat-state generation. We further investigate the effects of backscattering, waveguide coupling, and intrinsic losses on the fidelities of the generated cat states. Our scheme may find applications in nonreciprocal quantum information processing and chiral quantum networks.
\end{abstract}

\maketitle

\section{Introduction}
In quantum optics, superpositions of two coherent states with equal amplitudes and opposite phases are commonly referred to as Schr\"odinger cat states~\cite{schrodinger1935gegenwartige,PhysRevLett.57.13}.
Owing to their pronounced nonclassical properties, such states have attracted considerable attention in both fundamental studies of quantum mechanics and emerging quantum technologies.
From a fundamental perspective, these states provide an important platform for investigating macroscopic quantum coherence~\cite{PhysRevLett.54.857,A-J-Leggett2002,bild2023schrodinger}, elucidating the mechanisms of quantum decoherence~\cite{RevModPhys.75.715,joos2013decoherence,PhysRevLett.77.4887}, and exploring the quantum-to-classical boundary~\cite{zurek1991decoherence,RevModPhys.85.1083}.
As valuable resources for quantum information processing, they also hold promise for quantum computation~\cite{PhysRevA.59.2631,PhysRevA.65.042305,PhysRevA.68.042319,Mirrahimi_2014,ofek2016extending,SciPostPhysLectNotes.72}, quantum metrology~\cite{PhysRevA.66.023819,PhysRevLett.107.083601}, quantum communication~\cite{RevModPhys.77.513,gilchrist2004schrodinger}, and quantum teleportation~\cite{PhysRevA.64.022313,LeeScience2011,LIAO2006115,PhysRevA.64.052308}.
To date, various schemes have been proposed for preparing Schr\"odinger cat states based on Kerr nonlinearities~\cite{miranowicz1990generation,grimm2020stabilization,he2023fast}, quantum state transfer~\cite{PhysRevLett.117.143601,PhysRevA.98.063814}, reservoir engineering~\cite{PhysRevLett.77.4728,asjad2014reservoir,PhysRevA.98.063801}, conditional displacements~\cite{monroe1996schrodinger,PhysRevA.56.4175,PhysRevLett.88.148301,PhysRevA.81.042311,PhysRevLett.116.163602,PhysRevA.93.033853,PhysRevLett.126.023602}, and conditional rotations~\cite{vlastakis2013deterministically,PhysRevA.45.5193,GUO1996332}.
In addition, photon counting, as a non-Gaussian measurement, provides an alternative route to the conditional preparation of Schr\"odinger cat states~\cite{PhysRevA.55.3184,ourjoumtsev2006generating,PhysRevLett.97.083604,sw9t-kfcl,joo2016implementation}.
For example, when a squeezed vacuum state is mixed with vacuum at a beam splitter, the detection of one or two photons in one output mode can herald approximate odd or even cat states, respectively, in the other output mode~\cite{PhysRevA.55.3184,PhysRevA.82.031802}.

Cavity magnonics studies the interaction between cavity fields and magnons, the collective spin excitations in ferrimagnetic materials such as yttrium iron garnet (YIG)~\cite{PhysRevLett.111.127003,PhysRevLett.113.156401}.
Owing to the high spin density and low magnetic damping of YIG, together with the wide tunability of the magnon frequency, cavity magnonic systems have emerged as a promising platform for exploring macroscopic quantum effects and building hybrid quantum networks~\cite{Lachance-Quirion_2019,YUAN20221,ZARERAMESHTI20221}.
In recent years, nonreciprocal phenomena in cavity magnonics have attracted growing interest for the direction-selective control of quantum states and the development of chiral quantum devices~\cite{lodahl2017chiral,sounas2017non,PhysRevApplied.10.047001}.
Through mechanisms such as the magnon Kerr nonlinearity~\cite{PhysRevB.94.224410,PhysRevApplied.12.034001}, the Barnett effect~\cite{barnett1915magnetization}, the Sagnac effect~\cite{maayani2018flying,PhysRevLett.121.153601,PhysRevA.114.023703}, and dissipative coupling~\cite{PhysRevLett.121.137203,PhysRevLett.123.127202}, a variety of nonreciprocal quantum phenomena have been investigated, including magnon blockade~\cite{wang2022dissipation,PhysRevA.110.063711}, quantum entanglement~\cite{PhysRevB.108.024105,PhysRevA.108.063704,PhysRevA.111.013713}, and quantum coherence~\cite{vmwj-9qm8}.
Alternatively, chiral cavity-magnon coupling offers a direct route to directional state manipulation without requiring mechanical rotation or strong intrinsic nonlinearities.
In a torus-shaped microwave cavity, the local field polarization and the handedness of magnetization precession determine the magnon coupling to the clockwise (CW) and counterclockwise (CCW) traveling-wave modes.
At specific sphere positions, the magnon mode couples to only one of them, selected by the bias magnetic field direction~\cite{PhysRevB.102.064416,PhysRevApplied.19.014030}.
This directional coupling has been exploited in proposals for nonreciprocal entanglement~\cite{Fan2025}, unidirectional squeezed-microwave emission~\cite{PhysRevA.108.033701}, and photon blockade~\cite{PhysRevA.114.023704}.
Meanwhile, several schemes have been proposed for preparing magnon Schr\"odinger cat states via magnon-photon entanglement and conditional measurements~\cite{PhysRevLett.127.087203}, superconducting-qubit-assisted control~\cite{PhysRevLett.129.037205,PhysRevA.110.053710}, or engineered two-magnon dissipation~\cite{PhysRevApplied.21.044018,PhysRevA.112.023709}.
However, how the direction selectivity of chiral cavity-magnon coupling can be exploited for the nonreciprocal preparation of magnon Schr\"odinger cat states remains largely unexplored.

\begin{figure*}[t]
 \centering
 \includegraphics[width=.75\textwidth]{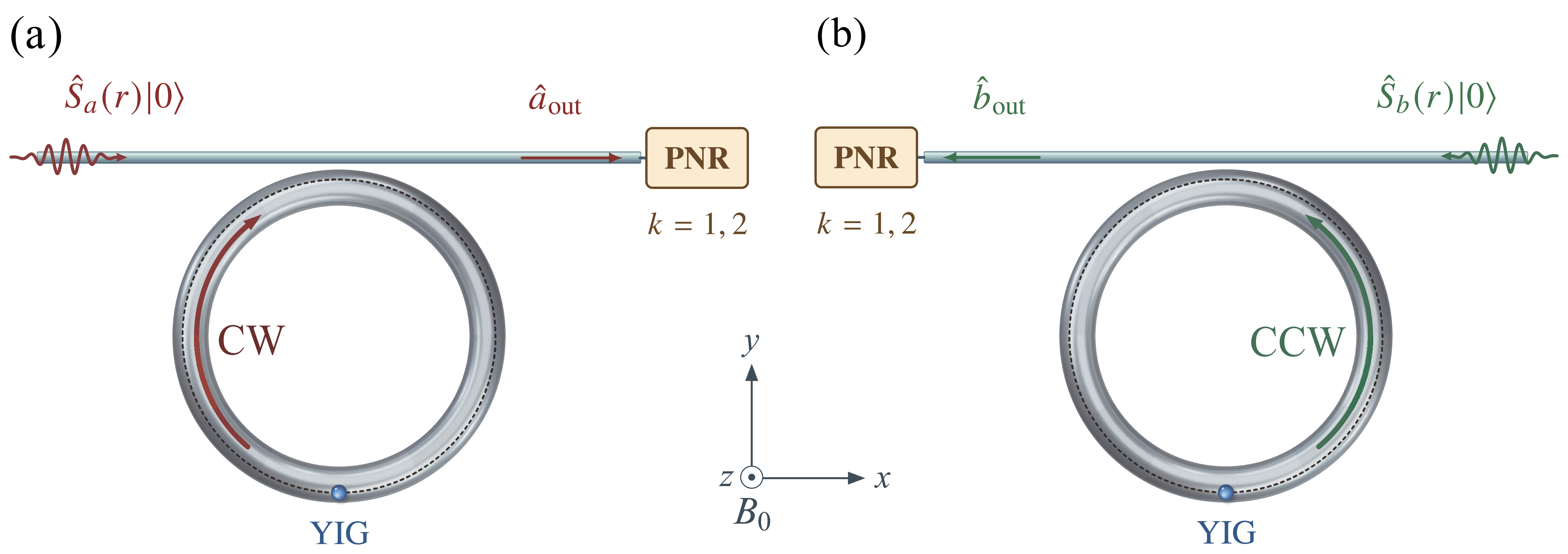}
 \caption{Schematic of nonreciprocal magnon cat-state generation via photon counting in a waveguide-coupled torus-shaped microwave cavity for (a) left and (b) right incidence. In separate trials, a squeezed vacuum pulse excites the CW or CCW cavity mode, respectively. The blue sphere represents the YIG sample. The bias field $+B_0$ points along $+z$, out of the cavity plane. For $g_a>0$ and $g_b=J=0$, only the CW mode couples to the magnon mode. A photon-number-resolving (PNR) detector monitors the only populated output, $\hat a_{\mathrm{out}}$ in (a) or $\hat b_{\mathrm{out}}$ in (b).}
 \label{fig1}
\end{figure*}

Here we combine chiral cavity-magnon coupling with photon counting to control which direction of incidence prepares a magnon cat state.
In the fully chiral limit without backscattering, a squeezed vacuum pulse excites the magnon mode for only one direction of incidence.
For this direction, one- and two-photon detection events herald approximate odd and even cat states, respectively.
For the opposite direction, the magnon mode remains in its vacuum state even when the same detection events occur.
Reversing the bias field switches the direction of preparation.
We compare the conditional Wigner functions, fidelities, and counting probabilities for the two inputs.
We then examine how the input squeezing and target amplitude affect the fidelity and how backscattering, waveguide coupling, and intrinsic losses modify the transfer of excitations to the magnon and the detectors.
We also quantify the loss of directional contrast due to imperfect chirality.

Section~\ref{Sec2} introduces the model and derives the conditional magnon state.
Section~\ref{Sec3} compares opposite directions of incidence and examines the effect of reversing the bias field.
Section~\ref{Sec4} analyzes the fidelity and robustness of the protocol.
Section~\ref{Sec5} summarizes our results.

\section{Model}\label{Sec2}

Figure~\ref{fig1} shows a waveguide side-coupled to a torus-shaped microwave cavity containing a YIG sphere.
The cavity supports two degenerate traveling-wave modes of frequency $\omega_c$.
A pulse incident from the left drives the CW mode $\hat a$, whereas a pulse incident from the right drives the CCW mode $\hat b$.
The fixed YIG sphere supports a Kittel mode $\hat m$ of frequency $\omega_m$ set by the bias field magnitude $B_0$~\cite{PhysRevLett.113.083603}.
We denote fields along $+z$ and $-z$ by $+B_0$ and $-B_0$, respectively.

In a frame rotating at the pulse carrier frequency $\omega_d$, the Hamiltonian in the rotating-wave approximation reads (we set $\hbar=1$ hereafter)
\begin{align}
 \hat H={}&-\Delta_c(\hat a^\dagger\hat a+\hat b^\dagger\hat b)
 -\Delta_m\hat m^\dagger\hat m \notag\\
 &+g_a(\hat a^\dagger\hat m+\hat m^\dagger\hat a)
 +g_b(\hat b^\dagger\hat m+\hat m^\dagger\hat b) \notag\\
 &+J(e^{i\phi}\hat a^\dagger\hat b+e^{-i\phi}\hat b^\dagger\hat a).
 \label{Ham}
\end{align}
Here $\Delta_c=\omega_d-\omega_c$ and $\Delta_m=\omega_d-\omega_m$.
We choose the mode phases so that the CW and CCW couplings $g_a$ and $g_b$ are real and nonnegative.
The backscattering amplitude from $b$ to $a$ is $Je^{i\phi}$, with $J\geq0$.
For $g_ag_bJ\ne0$, $\phi$ is the gauge-invariant phase around the loop $a\to m\to b\to a$~\cite{PhysRevApplied.21.064033}; if any link vanishes, the remaining phases can be absorbed into the mode definitions and phase references.
At $+B_0$, we choose the sphere position so that only the CW magnetic field corotates with the magnetization~\cite{PhysRevB.102.064416,PhysRevApplied.19.014030}.
In the fully chiral limit, $g_a>0$ and $g_b=0$, and reversing the bias field interchanges the two couplings.
Backscattering opens an indirect path $b\to a\to m$ even for $g_b=0$.

In separate trials we inject the same squeezed vacuum pulse of duration $\tau$ from opposite ends of the waveguide, labeling the input channels by $j=a$ for left incidence and $j=b$ for right incidence.
The waveguide input fields obey $[\hat\mu_{\mathrm{in}}(t),\hat\nu_{\mathrm{in}}^\dagger(t')]=\delta_{\mu\nu}\delta(t-t')$ for $\mu,\nu\in\{a,b\}$.
Only the temporal mode $\hat X_j=\int_0^{\tau}f^*(t)\hat j_{\mathrm{in}}(t)\,dt$ is populated~\cite{PhysRevX.5.041017,PhysRevLett.123.123604}.
Thus $[\hat\mu_{\mathrm{in}}(t),\hat X_j^\dagger]=\delta_{\mu j}f(t)$, and $\int_0^{\tau}|f(t)|^2\,dt=1$ gives $[\hat X_j,\hat X_j^\dagger]=1$.
With the squeezing phase chosen such that $\hat S_j(r)=\exp[(r/2)(\hat X_j^{\dagger 2}-\hat X_j^2)]$, the incident state is~\cite{RevModPhys.84.621}
\begin{equation}
 |\psi_{\mathrm{in}}\rangle=\hat S_j(r)|0\rangle
 =\frac{1}{\sqrt{\cosh r}}\exp\!\left[
 \frac{\tanh r}{2}\hat X_j^{\dagger 2}\right]|0\rangle .
 \label{Psi}
\end{equation}
We keep the envelope $f(t)$, squeezing strength $r\geq0$, and squeezing phase fixed when changing the input direction.
The cavity and magnon modes, the loss reservoirs, and all orthogonal input modes are initially in their vacuum states.

The linear dynamics conserve the total excitation number including the reservoirs, so it suffices to solve the single-excitation dynamics.
In the basis $(a,b,m)$, the single-excitation matrix of Eq.~(\ref{Ham}) is
\begin{equation}
 H_1=\begin{pmatrix}
 -\Delta_c & Je^{i\phi} & g_a\\
 Je^{-i\phi} & -\Delta_c & g_b\\
 g_a & g_b & -\Delta_m
 \end{pmatrix}.
 \label{Ham1}
\end{equation}
For $o\in\{a,b,m\}$, we write the Heisenberg operator as $\hat o(t)=u_{oj}(t)\hat X_j+\hat o_\perp(t)$, where $\hat o_\perp(t)$ contains only initially unoccupied modes; equivalently, $u_{oj}(t)=[\hat o(t),\hat X_j^\dagger]$.
The total cavity decay rate (linewidth) is $\kappa_c=\kappa_e+\kappa_i$, where $\kappa_e$ is the waveguide coupling rate and $\kappa_i$ is the intrinsic cavity loss rate, while the magnon decay rate is $\kappa_m$.
In the Markov approximation, the waveguide output fields obey $\hat\mu_{\mathrm{out}}(t)=\hat\mu_{\mathrm{in}}(t)-\sqrt{\kappa_e}\,\hat\mu(t)$ for $\mu=a,b$~\cite{PhysRevA.31.3761}.
The intracavity and magnon amplitudes $\boldsymbol u_j=(u_{aj},u_{bj},u_{mj})^{\mathsf T}$ then satisfy
\begin{equation}
 \dot{\boldsymbol u}_j =
 \left[-iH_1-\tfrac12\operatorname{diag}(\kappa_c,\kappa_c,\kappa_m)\right]
 \boldsymbol u_j+\sqrt{\kappa_e}\,\boldsymbol e_j f(t),
 \label{HLeq}
\end{equation}
with $\boldsymbol u_j(0)=\boldsymbol 0$ and $\boldsymbol e_j$ being the unit vector for the driven cavity mode.
The corresponding output amplitudes $q_{\mu j}(t)=[\hat\mu_{\mathrm{out}}(t),\hat X_j^\dagger]$ are given by $q_{\mu j}(t)=\delta_{\mu j}f(t)-\sqrt{\kappa_e}\,u_{\mu j}(t)$ ($\mu=a,b$), where the two terms describe direct transmission and cavity radiation, respectively.

\begin{figure}[!tbp]
 \centering
 \includegraphics[width=.95\columnwidth]{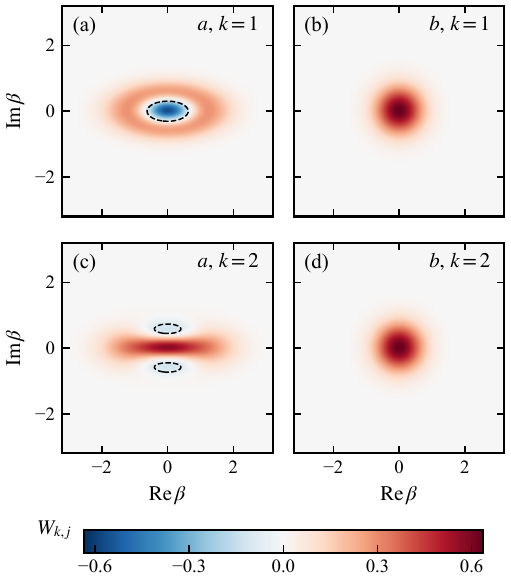}
 \caption{Wigner functions $W_{k,j}(\beta)$ of the conditional magnon states at $\tau=21.0$~ns for (a),(c) left ($j=a$) and (b),(d) right ($j=b$) incidence, conditioned on (a),(b) one-photon ($k=1$) and (c),(d) two-photon ($k=2$) detection. Dashed contours indicate $W_{k,j}=-0.08$. All panels share the same phase reference and color scale. Parameters are bias field $+B_0$, $\Delta_c=\Delta_m=0$, $g_a/2\pi=48$~MHz, $g_b=J=0$, $r=0.8$, and $(\kappa_e,\kappa_i,\kappa_m)/2\pi=(15,0.5,0.8)$~MHz.}
 \label{wigner}
\end{figure}

We assume ideal photon-number resolution and unit detection efficiency.
The photon count $k$ is the total number of photons detected in both outputs over $[0,t]$, with $0<t\leq \tau$; for $g_b=J=0$, only the output shown in each panel of Fig.~\ref{fig1} is populated.
For one incident photon, the probability of transfer to the magnon is $T_j(t)=|u_{mj}(t)|^2$, and the probability of reaching the detectors over $[0,t]$ is
\begin{equation}
 R_j(t)=\sum_{\mu=a,b}\int_0^t |q_{\mu j}(t')|^2\,dt' .
 \label{weights}
\end{equation}
The unobserved fraction $L_j(t)=1-T_j(t)-R_j(t)$ accounts for excitations remaining in the cavity, excitations lost to the reservoirs, and, for $t<\tau$, the part of the pulse that has yet to arrive.

Let $\hat U=\hat U(t)$ describe the joint evolution of the system and fields.
Since $\hat m(t)=\hat U^\dagger\hat m\hat U$, we have $[\hat m,\hat U\hat X_j^\dagger\hat U^\dagger]=\hat U[\hat m(t),\hat X_j^\dagger]\hat U^\dagger=u_{mj}(t)$, so $u_{mj}(t)$ is the coefficient of $\hat m^\dagger$ in $\hat U\hat X_j^\dagger\hat U^\dagger$.
We fix the magnon phase reference by representing the state as $\exp[i(\pi/2)\hat m^\dagger\hat m]\hat U|\psi_{\mathrm{in}}\rangle$, so that $e^{i\vartheta_j(t)}\sqrt{T_j(t)}=i u_{mj}(t)$ is positive at $\tau$ for the reference pulse incident from the left, as shown in Appendix~\ref{AppendixA}.
We use this same phase reference for both input directions and all parameter scans.
The normalized projections of the evolved input mode onto the monitored and unobserved subspaces define two collective modes $\hat p$ and $\hat e$, whose phases affect neither photon counting nor the partial trace.
Omitting $j$ and $t$, we obtain the joint state from Eq.~(\ref{Psi}) by the substitution
\begin{equation}
 \hat X^\dagger\longrightarrow
 e^{i\vartheta}\sqrt{T}\,\hat m^\dagger+
 \sqrt{R}\,\hat p^\dagger+\sqrt{L}\,\hat e^\dagger ,
 \label{map}
\end{equation}
where any term with zero weight is omitted.
Since all other monitored modes are in their vacuum states, detecting $k$ photons projects the populated output mode onto $|k\rangle_p$.

\begin{figure*}[t]
 \centering
 \includegraphics[width=.83\textwidth]{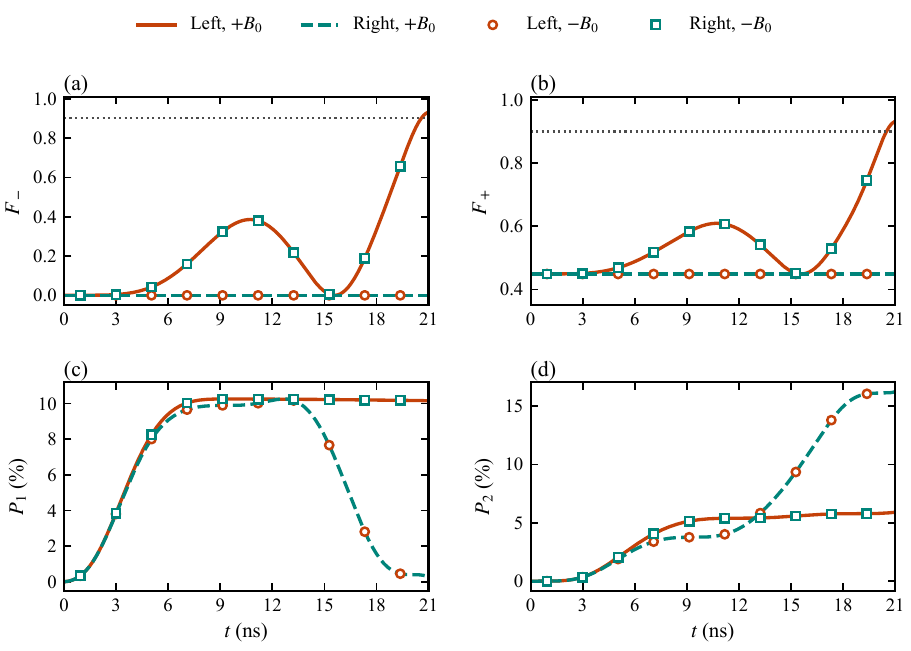}
 \caption{Effect of reversing the bias field on conditional magnon state preparation. (a) Odd-cat fidelity $F_-$ and (b) even-cat fidelity $F_+$ for $\alpha_0=1.2$. (c) One-photon counting probability $P_1$ and (d) two-photon counting probability $P_2$. The magnon state is evaluated at the end $t$ of the counting interval $[0,t]$ for a pulse of duration $\tau=21.0$~ns. Solid and dashed curves denote left and right incidence at $+B_0$. Circles and squares denote left and right incidence at $-B_0$, with $g_a$ and $g_b$ interchanged. Horizontal dotted lines in (a) and (b) mark $F_\pm=0.90$. Other parameters are as in Fig.~\ref{wigner}.}
 \label{direction}
\end{figure*}

Consider first the lossless case $L=0$.
Because the squeezed vacuum contains only even photon numbers, the magnon number must have the same parity as $k$.
For $r>0$, $0<T<1$, and $\vartheta=0$, projecting Eq.~(\ref{map}) onto one and two detected photons gives
\begin{align}
 |\psi_1\rangle&\propto \hat m^\dagger
  e^{s\hat m^{\dagger 2}/2}|0\rangle,\notag\\
 |\psi_2\rangle&\propto (1+s\hat m^{\dagger 2})
  e^{s\hat m^{\dagger 2}/2}|0\rangle ,
 \label{states}
\end{align}
where $s=T\tanh r$.
The common factor is proportional to a squeezed vacuum $|0,r_{\mathrm{eff}}\rangle$ with $r_{\mathrm{eff}}=\operatorname{arctanh}s$, and the identity $\hat m|0,r_{\mathrm{eff}}\rangle=s\hat m^\dagger|0,r_{\mathrm{eff}}\rangle$ gives $|\psi_k\rangle\propto\hat m^k|0,r_{\mathrm{eff}}\rangle$ for $k=1,2$, which are the magnon analogs of photon-subtracted squeezed vacuum states~\cite{PhysRevA.55.3184,PhysRevA.82.031802}.
For $L>0$, an odd number of unobserved excitations reverses the magnon parity inferred from the count.
Denoting by $|\Psi_j(t)\rangle$ the joint state constructed from Eq.~(\ref{map}), projecting the monitored mode and tracing over the unobserved mode yields the unnormalized conditional state
\begin{equation}
 \widetilde\rho_{k,j}
 =\operatorname{Tr}_e\!\left[{}_p\langle k|\Psi_j(t)\rangle
       \langle\Psi_j(t)|k\rangle_p\right].
 \label{conditional}
\end{equation}
The $k$-photon counting probability is $P_{k,j}=\operatorname{Tr}\widetilde\rho_{k,j}$, and the normalized conditional state $\rho_{k,j}=\widetilde\rho_{k,j}/P_{k,j}$ is defined whenever $P_{k,j}>0$.

We compare the conditional states with the even and odd cat states
\begin{equation}
 |C_\pm\rangle=\frac{|\alpha_0\rangle\pm|-\alpha_0\rangle}
 {\sqrt{2(1\pm e^{-2\alpha_0^2})}} ,
 \label{cats}
\end{equation}
taking $\alpha_0>0$ along the fixed real axis and using $\alpha_0=1.2$ unless stated otherwise.
The fidelities for one- and two-photon detection are $F_{-,j}=\langle C_-|\rho_{1,j}|C_-\rangle$ and $F_{+,j}=\langle C_+|\rho_{2,j}|C_+\rangle$, respectively.
To resolve the interference fringes without specifying a target state, we also evaluate the Wigner function from the displaced parity operator~\cite{PhysRevA.15.449},
\begin{equation}
 W_{k,j}(\beta)=\frac{2}{\pi}\operatorname{Tr}\!
 \left[\rho_{k,j}\hat D(\beta)(-1)^{\hat m^\dagger\hat m}
 \hat D^\dagger(\beta)\right],
 \label{Wignereq}
\end{equation}
where $\hat D(\beta)=\exp(\beta\hat m^\dagger-\beta^*\hat m)$.

\section{Nonreciprocal generation of magnon cat states}\label{Sec3}

We first compare the two input directions at $+B_0$ on resonance, $\Delta_c=\Delta_m=0$, for $g_b=J=0$.
We take $g_a/2\pi=48$~MHz, a coupling strength reported for a YIG sphere in a torus-shaped microwave cavity~\cite{PhysRevApplied.19.014030}.
For the waveguide-coupled system, we choose $(\kappa_e,\kappa_i,\kappa_m)/2\pi=(15,0.5,0.8)$~MHz, so that the cavity decays predominantly into the monitored waveguide.
The pulse duration is $\tau=21.0$~ns and the squeezing strength is $r=0.8$.
At this reference operating point, the envelope in Eq.~(\ref{eq:pulse}) maximizes magnon excitation for left incidence subject to the constraint that the cavity be empty at $\tau$ for either input.
We keep this envelope fixed in all scans.

\begin{figure*}[t]
 \centering
 \includegraphics[width=.83\textwidth]{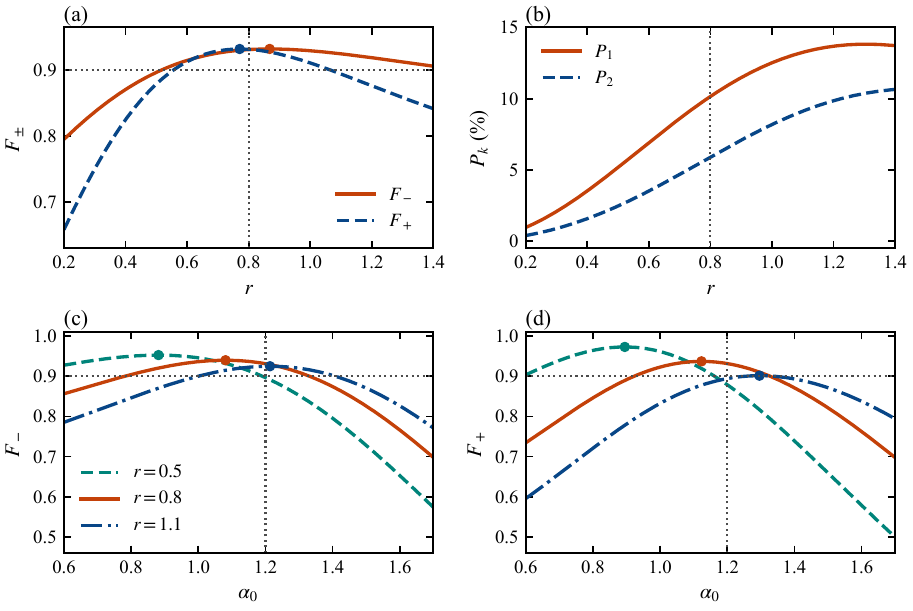}
 \caption{Fidelities and counting probabilities for left incidence at $+B_0$ and $t=\tau$. (a) Fidelities $F_\pm$ at $\alpha_0=1.2$ and (b) counting probabilities $P_1$ and $P_2$ versus the squeezing strength $r$. (c) Odd-cat and (d) even-cat fidelities versus the target amplitude $\alpha_0$ for the three values of $r$ indicated in (c). Dots mark the fidelity maxima in (a), (c), and (d). Vertical dotted lines indicate $r=0.8$ in (a) and (b) and $\alpha_0=1.2$ in (c) and (d), and horizontal dotted lines in (a), (c), and (d) mark $F_\pm=0.90$. Other parameters are as in Fig.~\ref{wigner}.}
 \label{target}
\end{figure*}

Figure~\ref{wigner} compares the conditional magnon Wigner functions at the end of the pulse.
For left incidence, the single-photon probabilities are $T_a=0.539$, $R_a=0.439$, and $L_a=0.022$.
In Fig.~\ref{wigner}(a), one-photon detection produces a negative central fringe, with $W_{1,a}(0)=-0.567$.
For two-photon detection, Fig.~\ref{wigner}(c) shows a positive central fringe, $W_{2,a}(0)=0.581$, flanked by two negative fringes with a minimum of $-0.129$.
At the origin, the Wigner function in Eq.~(\ref{Wignereq}) is $2/\pi$ times the mean magnon parity.
For $P_{1,j}>0$, the sum over unobserved excitations in Appendix~\ref{AppendixA} shows that $W_{1,j}(0)<0$ if and only if $T_j>L_j$.
Here $T_a>L_a$, so odd magnon numbers dominate after one-photon detection; the fidelity with a specific odd cat state also depends on the relative weights and phases of the number-state amplitudes.
For right incidence the pulse drives only the uncoupled CCW mode, so $T_b=0$.
The identical Gaussian profiles in Figs.~\ref{wigner}(b) and \ref{wigner}(d) are those of the vacuum state, $W(\beta)=(2/\pi)e^{-2|\beta|^2}$.
Of the two target states in Eq.~(\ref{cats}), only the even cat state has a vacuum component.
Consequently, $F_{-,b}=0$ and $F_{+,b}=1/\cosh(\alpha_0^2)=0.449$.
A one-photon detection event still occurs with probability $P_{1,b}=0.28\%$ because an odd number of photons can be lost through intrinsic cavity decay.
If the cavity is empty at $\tau$ and there is no intrinsic loss, all photons in this uncoupled channel reach the detector and $P_{1,b}=0$.

\begin{figure*}[t]
 \centering
 \includegraphics[width=.83\textwidth]{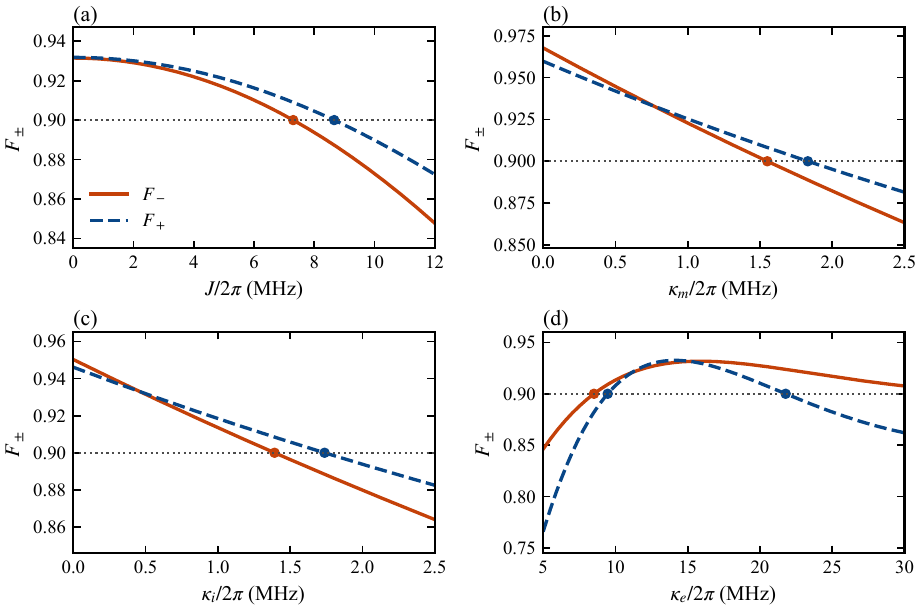}
 \caption{Odd- and even-cat fidelities for left incidence at $+B_0$ and $t=\tau$ as functions of (a) the backscattering strength $J$, (b) the magnon decay rate $\kappa_m$, (c) the intrinsic cavity loss rate $\kappa_i$, and (d) the waveguide coupling rate $\kappa_e$. Each panel varies one parameter about the reference values in Fig.~\ref{wigner} with $\alpha_0=1.2$, $\phi=0$, and the pulse envelope fixed. Horizontal dotted lines mark $F_\pm=0.90$, and dots indicate their intersections with the fidelity curves. The legend in (a) applies to all panels.}
 \label{robustness}
\end{figure*}

Figure~\ref{direction} shows how the fidelities and counting probabilities depend on the end time $t$ of the counting interval.
At $t=\tau$, left incidence gives $F_{-,a}=0.931$ and $F_{+,a}=0.932$, with heralding probabilities $P_{1,a}=10.16\%$ and $P_{2,a}=5.90\%$, respectively.
For right incidence the two-photon counting probability rises to $P_{2,b}=16.21\%$, although the magnon mode remains in its vacuum state.
For fixed squeezing, the count distribution depends only on $R_j$, which increases from $R_a=0.439$ to $R_b=0.992$ on reversing the input direction.
As Eq.~(\ref{parity}) shows, the magnon parity also depends on how the undetected excitations are distributed between the magnon and the unobserved modes.
This distinction is also apparent in the time evolution for left incidence.
Between $15.0$ and $21.0$~ns, $P_{1,a}$ changes only from $10.23\%$ to $10.16\%$, whereas $F_{-,a}$ rises from $0.020$ to $0.931$.
At $15.0$~ns, $T_a$ is only $0.011$ and $L_a$ is $0.575$, as part of the pulse has yet to arrive and a substantial fraction of the excitation remains in the cavity.
The two fidelities simultaneously exceed $0.90$ only during the last $0.425$~ns of the pulse.
Reversing the bias field interchanges $g_a$ and $g_b$.
For $J=0$, this is equivalent to exchanging the CW and CCW modes in Eqs.~(\ref{Ham1}) and (\ref{HLeq}).
Thus the curves for $+B_0$ in Fig.~\ref{direction} coincide with the symbols for $-B_0$ and the opposite input direction.

\section{Fidelity and robustness}\label{Sec4}

We consider left incidence at $+B_0$ and $t=\tau$, omitting the subscript $a$ unless we compare the two directions.
In Fig.~\ref{target}, varying $r$ changes the prepared state, whereas varying $\alpha_0$ changes only the target. At fixed $\alpha_0=1.2$, the odd- and even-cat fidelities in Fig.~\ref{target}(a) peak at $r=0.868$ and $0.771$, respectively.
Both exceed $0.90$ for $0.554\lesssim r\lesssim1.068$.
The reference value $r=0.8$ lies close to both maxima.
The dependence on $r$ can be understood from Eq.~(\ref{states}) in the lossless limit, where $s=T\tanh r$ sets the relative weights of the magnon number states. Increasing the squeezing beyond the fidelity maximum can still increase the heralding probability.
For example, in Fig.~\ref{target}(b), increasing $r$ from $0.8$ to $1.0$ raises $P_1$ from $10.16\%$ to $12.52\%$ and $P_2$ from $5.90\%$ to $8.19\%$.
The odd-cat fidelity changes little, from $0.931$ to $0.930$, while the even-cat fidelity drops from $0.932$ to $0.911$. Figures~\ref{target}(c) and \ref{target}(d) show how closely each conditional state approximates cat states of different amplitudes along the same real axis. At $r=0.8$, the odd-cat fidelity reaches $0.940$ at $\alpha_0=1.081$, and the even-cat fidelity reaches $0.937$ at $\alpha_0=1.123$. Both maxima shift to larger amplitudes as the squeezing increases. We retain the common target amplitude $\alpha_0=1.2$ in the following comparisons.

Figure~\ref{robustness} shows the effect of varying one system parameter at a time for $r=0.8$ and $\alpha_0=1.2$.
With the pulse shape fixed, the cavity can retain an excitation at $\tau$.
From Eqs.~(\ref{HLeq}) and (\ref{weights}) together with $L_j(t)=1-T_j(t)-R_j(t)$, the excitation balance at $\tau$ gives
\begin{equation}
 \begin{aligned}
 &L_j(\tau)=\sum_{\mu=a,b}|u_{\mu j}(\tau)|^2\\
 &\quad+\int_0^{\tau}\!\!\left[
 \kappa_i\sum_{\mu=a,b}|u_{\mu j}(t)|^2+
 \kappa_m|u_{mj}(t)|^2\right]dt ,
 \end{aligned}
 \label{loss}
\end{equation}
where the first term is the residual cavity population and the integral is the probability of dissipation during the pulse.
For $J>0$, we count both transmitted and reflected photons as in Eq.~(\ref{weights}), where a circulator can route the reflected field to a second detector.
Since only the collective mode $\hat p$ is populated, all pairs of port counts $(k_a,k_b)$ with the same total $k=k_a+k_b$ yield the same normalized state $\rho_{k,j}$, as shown in Appendix~\ref{AppendixA}; monitoring transmission alone would instead add the reflected fraction to $L_j$.

In Fig.~\ref{robustness}(a), the odd- and even-cat fidelities fall to $0.90$ at $J/2\pi=7.30$ and $8.66$~MHz, respectively.
Increasing $J/2\pi$ from $0$ to $10$~MHz raises $L$ from $0.022$ to $0.044$.
The residual cavity population grows from $0$ to $0.023$, while the dissipated fraction decreases slightly from $0.022$ to $0.021$.
For right incidence, the indirect path $b\to a\to m$ gives only $T_b=4.1\times10^{-5}$ at $J/2\pi=10$~MHz for the chosen pulse.
Figures~\ref{robustness}(b) and \ref{robustness}(c) compare magnon decay and intrinsic cavity loss, whose contributions to Eq.~(\ref{loss}) are weighted by the time integrals of the respective mode populations.
As $\kappa_m/2\pi$ increases, $F_-$ and $F_+$ reach $0.90$ at $1.55$ and $1.83$~MHz, respectively, while the corresponding values of $\kappa_i/2\pi$ are $1.39$ and $1.74$~MHz.
In all three scans the odd-cat fidelity falls below $0.90$ first.

The waveguide coupling rate $\kappa_e$ enters both the cavity linewidth and the drive in Eq.~(\ref{HLeq}).
In Fig.~\ref{robustness}(d), both fidelities first increase and then decrease with $\kappa_e$.
The odd- and even-cat fidelities reach their maxima at $\kappa_e/2\pi=15.87$ and $14.13$~MHz, respectively, and both exceed $0.90$ for $\kappa_e/2\pi$ between approximately $9.47$ and $21.78$~MHz.
The decrease at large $\kappa_e$ occurs even as more of the pulse is transferred to the magnon.
Increasing $\kappa_e/2\pi$ from $15$ to $25$~MHz raises $T$ from $0.539$ to $0.659$ and lowers $R$ from $0.439$ to $0.312$.
Over this interval $P_2$ falls from $5.90\%$ to $4.08\%$ and $F_+$ from $0.932$ to $0.882$.
As Eq.~(\ref{states}) illustrates, increasing $T$ changes the relative number-state amplitudes and can reduce the overlap with a fixed target.
At fixed total cavity linewidth $\kappa_c=\kappa_e+\kappa_i$, Eq.~(\ref{HLeq}) gives $u_{ma}\propto\sqrt{\kappa_e}$ for the same pulse and hence $T\propto\kappa_e$.
At $\kappa_c/2\pi=15.5$~MHz, reducing $\kappa_e/2\pi$ from $15$ to $14$~MHz and increasing $\kappa_i/2\pi$ from $0.5$ to $1.5$~MHz lowers $T$ from $0.539$ to $0.503$; the odd-cat fidelity decreases from $0.931$ to $0.896$, while the two-photon counting probability increases from $5.90\%$ to $6.22\%$.

Imperfect chirality ($g_b>0$) directly couples the CCW mode $b$ to the magnon mode $m$ (and also opens the path $b\to m\to a$) even at $J=0$, reducing the contrast between input directions.
For $J=0$ and fixed $g_a$, increasing $g_b/g_a$ from $0$ to $0.05$ and $0.10$ changes each left-incidence fidelity by less than $0.001$.
For right incidence, however, $F_{-,b}$ rises from $0$ to $0.099$ and $0.278$, respectively.
With all three couplings present, the loop phase $\phi$ also affects the transfer amplitude.
For example, at $g_b/g_a=0.10$ and $J/2\pi=5$~MHz, varying $\phi$ from $0$ to $\pi/2$ changes the odd-cat fidelity for left incidence from $0.916$ to $0.915$, while the even-cat fidelity remains $0.920$ to three decimal places.

Microwave squeezing in a strong magnetic field~\cite{vaartjes2024strong}, photon-number-resolved detection of a propagating microwave mode~\cite{PhysRevApplied.14.044022}, and magnon Wigner tomography~\cite{PhysRevLett.130.193603} have been demonstrated separately.
The fidelities at $\tau$ require counting over the full 21.0-ns pulse.
The 0.425-ns window in Fig.~\ref{direction} concerns only the end time of the counting interval.
For later readout, one must suppress cavity-magnon exchange or account for it during storage.

\section{Conclusion}\label{Sec5}

In conclusion, we have proposed a scheme for the nonreciprocal generation of magnon Schr\"odinger cat states in a waveguide-coupled torus-shaped microwave cavity via photon counting. In the fully chiral limit without backscattering ($J=0$), a squeezed vacuum pulse excites the magnon mode for only one direction of incidence. For this direction, one- and two-photon detection events in the output field herald approximate odd and even magnon cat states, respectively. At the reference operating point, both fidelities exceed $0.93$ for a target cat-state amplitude of $\alpha_0=1.2$, with corresponding heralding probabilities of $10.16\%$ and $5.90\%$. For the opposite direction of incidence, the magnon mode remains in its vacuum state, even though the two-photon counting probability reaches $16.21\%$. Reversing the bias magnetic field interchanges the roles of the two input directions.

We have further investigated the effects of backscattering, waveguide coupling, and intrinsic losses on cat-state generation. For a fixed incident pulse shape, backscattering leaves residual excitations in the cavity at the end of the pulse, thereby reducing the cat-state fidelities. Even at a fixed total cavity linewidth, the relative contributions of waveguide coupling and intrinsic cavity loss affect both magnon excitation and photon-counting statistics. Our results show that the direction of magnon cat-state preparation can be magnetically controlled, which may find applications in nonreciprocal quantum information processing and chiral quantum networks.

\begin{acknowledgments}
This work was supported by the National Natural Science Foundation of China (Grant No.~11874251), the Xi'an Science and Technology Plan Project (Grant No.~23KGDW0026-2022), and the Natural Science Basic Research Program of Shaanxi (Program No.~2026JC-YBMS-0031).
\end{acknowledgments}

\appendix
\section{Pulse shape and conditional state}
\label{AppendixA}

We first derive the normalized pulse envelope that maximizes the transfer probability $T_a(\tau)$ for left incidence while leaving both cavity modes empty at the end of the pulse for either input direction.
Let $M$ be the coefficient matrix in Eq.~(\ref{HLeq}) at the reference point, where $\Delta_c=\Delta_m=g_b=J=0$, $g_a>0$, and $\kappa_e>0$.
For $o\in\{a,b,m\}$ and $j\in\{a,b\}$, we define the response kernels $K_{oj}(t)=\sqrt{\kappa_e}\,[e^{M(\tau-t)}]_{oj}$; with $\boldsymbol u_j(0)=\boldsymbol 0$, Eq.~(\ref{HLeq}) gives $u_{oj}(\tau)=\int_0^\tau K_{oj}(t)f(t)\,dt$.
The only nonzero off-diagonal entries of $M$ are $M_{am}=M_{ma}=-ig_a$.
To determine the phases of the response kernels, we introduce $V=\operatorname{diag}(1,1,i)$.
The coefficient matrix governing the transformed amplitudes $V\boldsymbol u_j=(u_{aj},u_{bj},i u_{mj})^{\mathsf T}$ is the real matrix
\[
 VMV^{-1}=
 \begin{pmatrix}
 -\kappa_c/2&0&-g_a\\
 0&-\kappa_c/2&0\\
 g_a&0&-\kappa_m/2
 \end{pmatrix}.
\]
Because $VMV^{-1}$ is real, $e^{(VMV^{-1})(\tau-t)}=Ve^{M(\tau-t)}V^{-1}$ is also real.
In particular, $iK_{ma}(t)=\sqrt{\kappa_e}\,[e^{(VMV^{-1})(\tau-t)}]_{ma}$ is real, so $K_{ma}$ is purely imaginary, whereas $K_{aa}$ and $K_{bb}$ are real.

Since the $b$ mode is decoupled from the other two modes, $K_{ab}=K_{ba}=K_{mb}=0$.
For incidence from direction $j$, the total mean cavity photon number at $\tau$ is therefore $\sinh^2 r\sum_{\mu=a,b}|u_{\mu j}(\tau)|^2=\sinh^2 r\,|u_{jj}(\tau)|^2$.
For $r>0$, the cavity is empty at $\tau$ for both input directions if and only if $\int_0^\tau K_{aa}(t)f(t)\,dt=\int_0^\tau K_{bb}(t)f(t)\,dt=0$.
Let $\mathcal P_\perp$ denote the orthogonal projector in $L^2[0,\tau]$ onto the complement of $\operatorname{span}\{K_{aa},K_{bb}\}$.
For any normalized envelope satisfying these constraints, $\mathcal P_\perp f=f$.
Because $K_{aa}$ and $K_{bb}$ are real, $K_{ma}$ is purely imaginary and $\mathcal P_\perp^\dagger=\mathcal P_\perp$, we have $u_{ma}(\tau)=i\int_0^\tau [\operatorname{Im}K_{ma}(t)](\mathcal P_\perp f)(t)\,dt=i\int_0^\tau [\mathcal P_\perp(\operatorname{Im}K_{ma})](t)f(t)\,dt$.
The Cauchy--Schwarz inequality then gives $|u_{ma}(\tau)|\leq\|\mathcal P_\perp(\operatorname{Im}K_{ma})\|_2$, which is attained by the real envelope
\begin{equation}
 f(t)=-\frac{[\mathcal P_\perp(\operatorname{Im}K_{ma})](t)}
 {\|\mathcal P_\perp(\operatorname{Im}K_{ma})\|_2}.
 \label{eq:pulse}
\end{equation}
The overall minus sign fixes $u_{ma}(\tau)=-i|u_{ma}(\tau)|$, so that $i u_{ma}(\tau)>0$ in the phase convention of Sec.~\ref{Sec2}.

To calculate the conditional magnon state, we express the incident squeezed vacuum of Eq.~(\ref{Psi}) in the Fock basis as $|\psi_{\mathrm{in}}\rangle=\sum_{N=0}^\infty c_N|N\rangle_{X_j}$, where $c_{2h+1}=0$ and $c_{2h}=\sqrt{(2h)!}\,(\tanh r)^h/(2^h h!\sqrt{\cosh r})$ for $h=0,1,\ldots$.
For simplicity, we suppress the input index and time argument.
For $n$ magnons, $k$ detected photons, and $\ell$ unobserved excitations, conservation of excitation number requires $N=n+k+\ell$.
Expanding the $N$th power of the creation operator on the right-hand side of Eq.~(\ref{map}) yields the amplitude
\begin{equation}
 A^{(k)}_{n\ell}=c_N
 \sqrt{\frac{N!}{n!\,k!\,\ell!}}\,
 (e^{i\vartheta}\sqrt T)^n R^{k/2}L^{\ell/2}.
 \label{fock}
\end{equation}
Tracing over the unobserved mode gives $\langle n|\widetilde\rho_k|n'\rangle=\sum_{\ell=0}^\infty A^{(k)}_{n\ell}A^{(k)*}_{n'\ell}$, with $P_k=\operatorname{Tr}\widetilde\rho_k$ as in Sec.~\ref{Sec2}.
For $R>0$, let $\eta$ be the probability that a photon in the collective output mode $\hat p$ is detected at port $a$.
For $k=k_a+k_b$, expanding $|k\rangle_p$ in the two-port Fock basis shows that resolving the port counts multiplies $\widetilde\rho_k$ by $\binom{k}{k_a}\eta^{k_a}(1-\eta)^{k_b}$.
This factor cancels upon normalization, so all port-count pairs with the same total count and nonzero probability yield the same conditional magnon state.

To relate the photon-counting probabilities to the magnon parity, we introduce the photon-number generating function of the incident squeezed vacuum, $G(x)=\sum_{N=0}^\infty |c_N|^2x^N=\operatorname{sech}r/\sqrt{1-x^2\tanh^2 r}$.
For $N\geq k$, summing $x^n|A^{(k)}_{n\ell}|^2$ over $n+\ell=N-k$ gives $|c_N|^2\binom{N}{k}R^k(L+Tx)^{N-k}$.
Summing over $N$ yields
\begin{equation}
 \sum_{n=0}^\infty x^n\langle n|\widetilde\rho_k|n\rangle
 =\frac{R^k}{k!}G^{(k)}(L+Tx),
 \label{parity}
\end{equation}
where $G^{(k)}$ is the $k$th derivative of $G$.
At $x=1$, we obtain $P_k=R^kG^{(k)}(1-R)/k!$.
At $x=-1$, the left-hand side equals $\pi P_k W_k(0)/2$ by Eq.~(\ref{Wignereq}) for $P_k>0$.
For $P_1=R G'(L+T)>0$, we thus have $W_1(0)=(2/\pi)G'(L-T)/G'(L+T)$.
Here $P_1>0$ implies $r>0$ and $G'(L+T)>0$.
Because $G'(x)=x\tanh^2r\,\operatorname{sech}r/(1-x^2\tanh^2r)^{3/2}$ has the same sign as $x$ on $[-1,1]$, it follows that $W_1(0)<0$ if and only if $T>L$.

For Figs.~\ref{wigner}--\ref{robustness}, we use $4001$ equally spaced time points on $[0,\tau]$ and trapezoidal integration for the pulse projection, response integrals, and output intensities.
Figure~\ref{wigner} uses a $241\times241$ grid on $[-3.2,3.2]^2$.
In Fig.~\ref{direction}, we plot the results at every tenth time step, starting at $t=0.0525$~ns.
For left incidence at $+B_0$, we determine the times at which $F_-$ and $F_+$ reach $0.90$ by linear interpolation on the full time grid.
The later of the two times marks the beginning of the common fidelity window.
In evaluating Eq.~(\ref{fock}), we retain $0\leq n,\ell<50$ independently.
For left incidence at the reference point and $t=\tau$, increasing both cutoffs to $96$ changes the probabilities and fidelities by less than $10^{-10}$, and doubling the number of time intervals changes them by less than $10^{-6}$.

\bibliography{Reference}
\end{document}